\documentclass[conference,a4paper]{APSIPA2026}
\usepackage{amsmath}
\usepackage{graphicx}
\usepackage{multirow}
\usepackage{threeparttable}

\usepackage{comment}
\usepackage{tabularray}
\usepackage{amsfonts}
\usepackage{amssymb}

\usepackage[table]{xcolor}

\usepackage{geometry}
\usepackage{fancyhdr}

\fancypagestyle{firststyle}{
  \fancyhf{}
  \fancyhead[C]{2026 Asia Pacific Signal and Information Processing Association Annual Summit and Conference (APSIPA ASC)}
}

\begin{document}

\title{UniGen: Towards Unified Multimodal Generative Modeling for Simultaneous Language-Guided Speech and Image Synthesis}

\author{
\authorblockN{
Chung Tran\authorrefmark{1}, 
Xiaoxue Gao\authorrefmark{2},
Sakriani Sakti\authorrefmark{1},
Nancy F. Chen\authorrefmark{2},
}

\authorblockA{
\authorrefmark{1}
Nara Institute of Science and Technology, Japan}

\authorblockA{
\authorrefmark{2}
Agency for Science, Technology and Research (A*STAR), Singapore}
}

\maketitle
\thispagestyle{firststyle}
\pagestyle{empty}

\begin{abstract}
Visual and spoken storytelling supports cognitive development and contextual vocabulary acquisition. However, existing approaches that rely on decoupled text-to-image and text-to-speech pipelines can lead to architectural complexity, while recent large multimodal models are unsuitable for resource-constrained environments. To address these limitations, we propose UniGen, a unified and efficient model for generating high-fidelity images and natural speech from textual input. UniGen leverages a shared language model with dual dedicated branches for multimodal synthesis. We also introduce the Synaptic-Adaptive Layer, a parameter-efficient adaptation mechanism that enables the acquisition of new modalities while preserving the model's original core generative integrity. 
Additionally, we propose a multimodal ranking metric to evaluate cross-modal contextual alignment, demonstrating that UniGen's synchronized tri-modal outputs (text, image, speech) effectively enhance knowledge acquisition. 
\end{abstract}


\section{Introduction}
Recent advancements in artificial intelligence (AI), driven by large language models (LLMs) such as GPT-4 \cite{openai_gpt-4_2023}, LLaMA-3 \cite{dubey_llama_2024}, and Qwen2.5 \cite{yang_qwen25_2024}, have significantly expanded the boundaries of AI, making powerful tools more accessible to a broader audience. By representing heterogeneous data as discrete token sequences within a unified autoregressive framework, LLMs have been adapted to image and speech generation \cite{van_den_oord_neural_2017, borsos2023audiolm}. 

In the realm of vision, noteworthy achievements in text-to-image (T2I) generation have seen LLM-based approaches produce high-fidelity imagery that rivals or even surpasses the performance of specialized diffusion-based architectures~\cite{sun_autoregressive_2024, tian_visual_2024}. Simultaneously, the domain of speech synthesis has undergone a parallel transformation. In particular, modern LLM-driven text-to-speech (TTS) systems \cite{jing2025enhancing,wu2025smiip} are able to generate highly natural-sounding speech \cite{wang_neural_2023, gao2025multigen,pei2026unified} while exhibiting advanced capabilities such as prompt-based emotional control and robust zero-shot learning \cite{xie2025towards, du_cosyvoice_2024, gao2025prompt, wang_spark-tts_2025, gao2025emo,luoopenomni}. However, despite these localized successes, most existing state-of-the-art models remain "modality-separated," meaning they are optimized for independent tasks rather than holistic, cross-modal reasoning and generation.

Bridging these silos has become the next frontier, with recent efforts attempting to unify diverse generative capabilities within a single multimodal architecture, such as Ming-Omni \cite{Mingomni2025}.
However, Ming-Omni achieves multimodal generation by integrating multiple external components, including diffusion-based image generators, into a unified pipeline. 
While functional, this approach significantly inflates parameter counts and introduces immense computational overhead. Furthermore, the inherent architectural complexity of managing multiple disparate engines hinders scalability and creates significant bottlenecks for real-world deployment under strict resource constraints, where a truly integrated, native multimodal backbone is required.

These limitations highlight the urgent need for a unified, computationally efficient architecture capable of concurrent multimodal generation. To address this challenge, we propose \textbf{UniGen}, a unified LLM-based model that generates high-fidelity images and natural-sounding speech. \textbf{UniGen} builds upon a shared autoregressive backbone with two dedicated decoding branches for image and speech generation. This design enables the model to learn a unified semantic representation while allowing modality-specific decoding, resulting in efficient and coherent multi-output generation. To effectively leverage pretrained knowledge while extending the model to new modalities, we further introduce Synaptic-Adaptive Layers, a parameter-efficient adaptation mechanism that facilitates modality specialization without compromising the backbone’s original generative capabilities. In addition, this research proposes a multimodal ranking metric to quantify the effectiveness of UniGen's multimodal output for knowledge acquisition. 

Extensive experiments demonstrate that \textbf{UniGen} achieves competitive performance with large-scale multimodal systems, Ming-Omni \cite{Mingomni2025}, while substantially reducing model parameters. Moreover, UniGen maintains competitive performance comparable to specialized state-of-the-art models in both speech synthesis (e.g., VITS \cite{kim_conditional_2021} and CosyVoice2 \cite{du_cosyvoice_2024}) and image generation (e.g., LlamaGen \cite{sun_autoregressive_2024}).

\begin{figure*}
    \centering
    \includegraphics[width=0.8\linewidth]{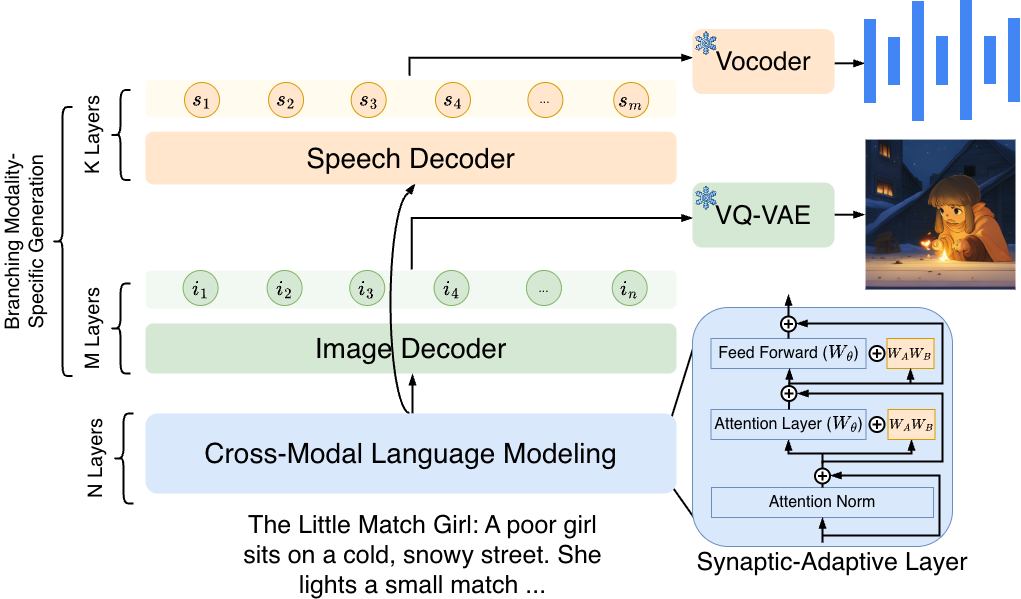}
    \caption{UniGen: the proposed model is capable of generating high-quality images and speech. The Synaptic-Adaptive Layer supports learning new capabilities while preserving the original generative integrity.}
    \label{fig:UniGen}
\end{figure*}

The main contributions of this paper are summarized as follows:

\begin{itemize}
    \item We propose a unified and efficient multimodal generative architecture capable of synthesizing both images and speech from a shared autoregressive backbone.
    \item We introduce Synaptic-Adaptive Layers, a parameter-efficient adaptation mechanism that enables effective modality extension while preserving pretrained capabilities.
    \item We design a branching decoding strategy that enables modality-specific generation.
    \item We propose a multimodal ranking metric to assess the effectiveness for knowledge acquisition.
\end{itemize}

\section{Methodology}
UniGen is a unified multimodal generative model capable of synthesizing high-fidelity images and natural speech conditioned on textual input.

\subsection{Cross-Modal Language Modeling}

At the core of UniGen lies a Cross-Modal Language Modeling (CMLM) backbone consisting of $N$ Transformer layers. The backbone receives a sequence of linguistic tokens $x = (x_1, \dots, x_T)$ and maps them into a shared semantic representation space that supports multimodal generation.

In this work, we adopt a pretrained autoregressive image generation model, LlamaGen~\cite{sun_autoregressive_2024}, as the foundation of the CMLM backbone. To extend this image-centric model to multimodal generation, we introduce Synaptic-Adaptive Layers (SAL) , a parameter-efficient modality extension mechanism built upon Low-Rank Adaptation (LoRA)~\cite{hu_lora_2022}. While LoRA is commonly employed as a parameter-efficient adaptation technique for task-specific fine-tuning, SAL repurposes low-rank adaptation as a modality-extension mechanism, enabling the backbone to integrate information from additional modalities while preserving its pretrained representational capacity. Specifically, for each Transformer layer, we inject learnable low-rank matrices into both the self-attention and feed-forward (FFN) submodules. Given a frozen weight matrix $W_\theta$, the adapted weight is defined as:

\[
W_{\beta} = W_{\theta} + \alpha \cdot W_A W_B,
\]

where $W_A \in \mathbb{R}^{d \times r}$ and $W_B \in \mathbb{R}^{r \times d}$ are trainable matrices with rank $r \ll d$, and $\alpha$ is a fixed scaling factor.

This design enables the model to learn modality-specific transformations (e.g., speech representations $f_\beta$) while preserving the original representational capacity of the pretrained image generator ($f_\theta$).

\subsection{Branching Modality-Specific Generation}
To achieve high-fidelity reconstruction, we propose a branching decoding strategy that transforms the shared semantic representation into discrete image and speech tokens.

\subsubsection{Image Decoding and Reconstruction}
For image generation, the input text $x$ is passed through the cross-modal language modeling to obtain the latent feature \(h_i\) with \(d\)-dimension:
\[
h_i = f_\theta(x), \quad h \in \mathbb{R}^{T \times d}.
\]
The output head $W_{\bar{\theta}}$ from the baseline model ( Llamagen \cite{sun_autoregressive_2024}) is kept frozen. The conditional distribution over \(N\) image tokens \( \bar{i_n} \) is:
\[
p_{\theta}(\bar{i_n} \mid x) = \prod_{n=1}^N \text{Softmax}(W_{\bar{\theta}} h[n]).
\]

To render these tokens into an image, we utilize a pre-trained VQ-VAE \cite{van_den_oord_neural_2017}. It decodes a discrete sequence $i$ into the final image $\hat{I}$:

\[
\hat{I} = \text{VQ-VAE}(\bar{i_n}).
\]

\subsubsection{Speech Decoding and Reconstruction}

To extend the framework to speech generation, we propose a lightweight speech decoding module $f_\phi$ attached on top of the adapted backbone. The input text is first processed through CMLM base $f_\beta$ and speech decoder $f_\phi$:
\[
h_s = f_\beta(x),
\]
\[
z_s = f_\phi(h_s), \quad z_s \in \mathbb{R}^{T \times d}.
\]

The $z_s$ features are projected into $M$ discrete speech tokens $\bar{s}$ on a trainable output head $W_{\bar{\phi}}$:
\[
p_{\phi}(\bar{s} \mid x) =
\prod_{m=1}^{M} \text{Softmax}(W_{\bar{\phi}} z_s[m]).
\]

During training, $\{W_A, W_B\}$ of CMLM, the speech decoder $f_\phi$, and the speech output head $W_{\bar{\phi}}$ are updated.

For waveform reconstruction, the predicted speech tokens $\bar{s}$ are converted into speech $\hat{S}$ using a pretrained Vocoder from CosyVoice2 \cite{du_cosyvoice_2024}.
\[
\hat{S} = \text{Vocoder}(\bar{s_m}).
\]

\subsubsection{UniGen Training Objective}

UniGen is trained using cross-entropy loss as follows:
\[
\mathcal{L}_{\phi} = 
\mathbb{E}_{(x,\bar{s})} \left[ - \sum_{m=1}^M 
\log p_{\phi}(\bar{s}_m \mid \bar{s}_{<m}, x) \right].
\]

\subsection{UniGen Design Properties}

The UniGen architecture is designed to satisfy three key properties:

\begin{itemize}
    \item \textbf{Preservation:} Freezing $f_\theta$ and $W_{\bar{\theta}}$ helps minimize the impact on image quality.
    \item \textbf{Efficiency:} Only the Synaptic-Adaptive Layers and the speech decoder are trainable, reducing the number of updated parameters.
    \item \textbf{Cross-modal Sharing:} The CMLM model provides a unified semantic representation across modalities, enabling generation of both image and speech tokens from the same textual input.
\end{itemize}

\section{Experimental Setup}
\textbf{Architecture}. The CMLM backbone is built on a pretrained 36-layer autoregressive image generator with 20 attention heads per layer and a hidden size of 1280. To enable speech generation, lightweight Synaptic-Adaptive Layers ($r$ = 16, $\alpha$ = 16) are incorporated into the self-attention and FFN submodules. The original pretrained output head of LlamaGen \cite{sun_autoregressive_2024} is retained for high-quality image generation, while an 8-layer decoding module is appended to the backbone to autoregressively produce discrete speech tokens. In total, the UniGen contains approximately 1B parameters, of which 225M are trainable.


\textbf{Training:} UniGen is fine-tuned on the LibriTTS \cite{zen_libritts_2019} dataset (585 hours, multi-speaker) for 100,000 steps using the AdamW optimizer \cite{loshchilov_decoupled_2019} \(\beta = (0.9, 0.999)\), weight decay = 0.01, learning rate \(1 \times 10^{-4}\), constant schedule. Training is conducted on a single H100 GPU for approximately two days, using a batch size of 14. The model minimizes cross-entropy loss, applies gradient clipping (\(\lVert g \rVert_2 \leq 1.0\)), and averages the last five checkpoints for stability.

\textbf{Evaluation}
To evaluate the proposed UniGen, we first perform an empirical study on architectural scaling, using WER and CER to assess the impact of model depth on 1,000 test-clean samples from LibriTTS \cite{zen_libritts_2019}. After that, we use Whisper-Large-V2 \cite{radford_robust_2023}, an Automatic Speech Recognition (ASR) model, to transcribe speech into text. Additionally, we perform subjective evaluations of speech and image quality across three metrics: Naturalness, Intelligibility, and Multimodal Ranking. Each subjective test involves 15 participants. For speech quality (Naturalness and Intelligibility), we compare UniGen, VITS \cite{kim_conditional_2021}, CosyVoice2 \cite{du_cosyvoice_2024}, MingOmni \cite{Mingomni2025}, and Ground Truth, with each system contributing 50 samples, resulting in 250 total. 

Regarding image synthesis, the Inception Score (IS) \cite{InceptionScore} is reported to compare UniGen with LlamaGen and recent multimodal models, including Ming-Omni \cite{Mingomni2025} and Unified-IO \cite{UnifiedIO}. Note that the IS is a widely used metric that measures the image quality and diversity of generated images.

\textbf{Multimodal Ranking:} To address the lack of effective evaluation methods for multimodal generation models, particularly in storytelling scenarios, we introduce a ranking-based metric to assess how different presentation formats influence information acquisition. The outputs are categorized into three levels: \textbf{Excellent}, \textbf{Acceptable}, and \textbf{Less Effective}.


\begin{itemize}
\item \textbf{Excellent}: Information is conveyed quickly, clearly, and effortlessly.
\item \textbf{Acceptable}: Information is sufficiently clear, though not optimal.
\item \textbf{Less Effective}: Information is understandable but lacks clarity and effectiveness.
\end{itemize}

At each level, the participant will select one of the following formats: (A) Text, (B) Speech, (C) Image, (D) Text + Speech, (E) Text + Image, (F) Speech + Image, or (G) Text + Speech + Image. The results are shown in Table~\ref{tab:ranking_metric}.

\section{Results}

\subsection{Effect of Model Depth on Speech Quality}
\begin{table}[h]
\centering
\caption{Comparison of WER and CER for TTS-Baseline and UniGen across Different Model Depths. UniGen achieves the best intelligibility with 8-layer}
\label{table:wer_cer_UniGen}
\resizebox{0.85\linewidth}{!}{%
\begin{tblr}{
  cells = {c},
  cell{1}{1} = {r=2}{},
  cell{1}{2} = {c=2}{},
  cell{1}{4} = {c=2}{},
  vlines,
  hline{1,3-8} = {-}{},
  hline{2} = {2-5}{},
}
Model Depths      & TTS-Baseline    &                 & UniGen        &                 \\
                  & WER$\downarrow$ & CER$\downarrow$ & WER$\downarrow$ & CER$\downarrow$ \\
2Layer            & 37.77           & 26.36           & 18.72           & 11.95           \\
4Layer            & 25.41           & 17.17           & 12.50           & 7.28            \\
6Layer            & 24.28           & 16.23           & 11.51           & 6.50            \\
8Layer (Proposed) & 22.65           & 15.26           & \textbf{10.64}  & \textbf{6.06}   \\
10Layer           & 22.50           & 15.42           & 11.07           & 6.12            
\end{tblr}
}
\end{table}

\begin{figure}[h]
\begin{center}
\includegraphics[width=1\linewidth]{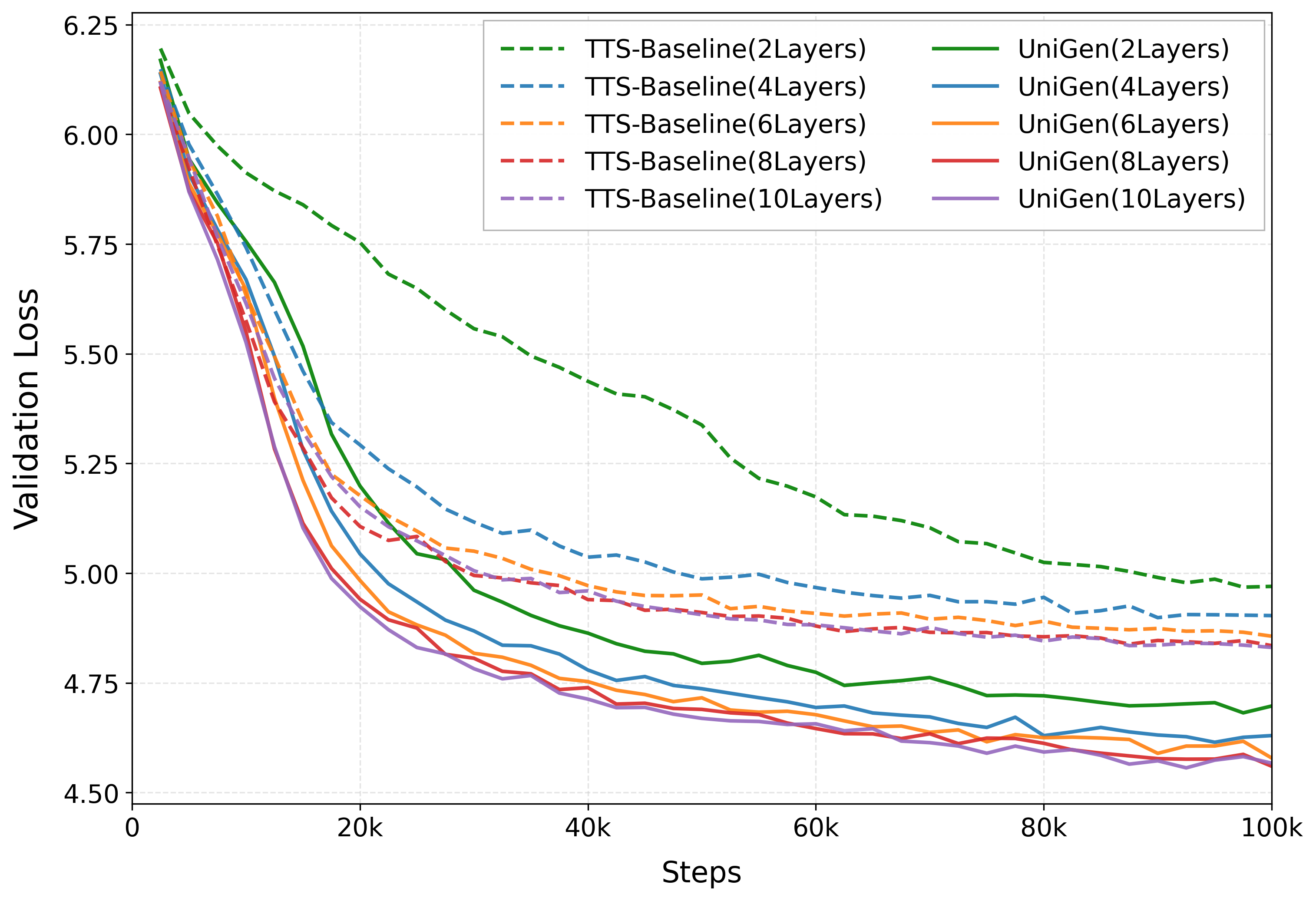}
\end{center}
\caption{Comparison of validation loss for TTS-Baseline and UniGen across Different Model Depths.}
\label{fig:validation_loss}
\end{figure}

Table~\ref{table:wer_cer_UniGen} presents a layer scaling experiment comparing UniGen with a TTS baseline across five network depths (2, 4, 6, 8, and 10 layers). The TTS baseline consists of K-Transformer layers trained exclusively for speech synthesis. In contrast, UniGen uses the same K-Transformer layers stacked into the CMLM backbone and integrates Synaptic-Adaptive Layers to adapt the speech component.

For evaluation, we synthesize 1,000 sentences from the LibriTTS test-clean subset and transcribe the generated speech using Whisper V2. The results indicate that UniGen consistently outperforms the baseline across all network depths. At the 8-layer configuration, UniGen achieves a WER of 10.64 and a CER of 6.06, compared to the baseline’s WER of 22.65 and CER of 15.26, corresponding to absolute reductions of 12.01 WER points and 9.20 CER points (relative reductions of 53.0\% and 60.3\%, respectively). Similar performance gains are observed at shallower depths (e.g., 2-layer and 4-layer models), demonstrating the effectiveness of the UniGen design.

Furthermore, as shown in Figure \ref{fig:validation_loss}, UniGen consistently achieves lower validation loss (lower is better) compared to the TTS baseline at similar depths, reinforcing the superiority of our proposed approach.


\subsection{Subjective Speech Quality Assessment}
\begin{table}[h]
\centering
\caption{Mean Opinion Scores (MOS) with 95\% confidence intervals.}
\label{ref:MOS}
\resizebox{\linewidth}{!}{%
\begin{tabular}{|c|c|c|c|} 
\hline
Method      & Naturalness$\uparrow$ & Intelligibility$\uparrow$ & RTF$\downarrow$          \\ 
\hline
GroundTruth & 4.20 ± 0.16 & 4.33 ± 0.12     & -            \\ 
\hline
VITS        & 3.88 ± 0.16 & 4.13 ± 0.15     & 0.04 ± 0.15  \\ 
\hline
CosyVoice2  & 3.92 ± 0.14 & \textbf{4.22 ± 0.13}     & 0.69 ± 0.11  \\ 
\hline
Ming-Omni      & 3.90 ± 0.15 & 4.21 ± 0.11     & 3.38 ± 0.42  \\ 
\hline
UniGen      & \textbf{4.03 ± 0.14} & 4.11 ± 0.14     & 1.30 ± 0.17  \\
\hline
\end{tabular}
}
\end{table}

We evaluate the Mean Opinion Scores (MOS) for speech quality on two metrics, Naturalness and Intelligibility, using pretrained VITS, pretrained CosyVoice2, and MingOmni, and our proposed UniGen, as shown in Table \ref{ref:MOS}. Among the generative models, UniGen achieves the highest score in Naturalness ($4.03 \pm 0.14$), surpassing VITS ($3.88 \pm 0.16$),  CosyVoice2 ($3.92 \pm 0.14$), and Ming-Omni ($3.90 \pm 0.15$). For Intelligibility, UniGen obtains $4.11 \pm 0.14$, which is slightly lower than CosyVoice2 ($4.22 \pm 0.13$), Ming-Omni ($4.21 \pm 0.11$), and VITS ($4.13 \pm 0.15$), but remains competitive. These results demonstrate UniGen’s ability to produce highly natural-sounding and intelligible speech. We also evaluate generation efficiency using the Real-Time Factor (RTF). UniGen achieves a substantially lower RTF compared to Ming-Omni (1.30 vs. 3.38), indicating significantly faster inference.

\subsection{Image Generation Quality}

\begin{table}[h]
\centering
\caption{Comparison of image generation quality and diversity between UniGen and multimodal models.}
\label{table:image_quality_is}
\resizebox{0.8\linewidth}{!}{
\begin{tabular}{|c|c|c|} 
\hline
Image Quality   & Inception Score (IS) $\uparrow$ & Params  \\ 
\hline
UnifiedIO-Base  & 4.31 $\pm$ 0.72 & 241M   \\ 
\hline
UnifiedIO-Large & 4.51 $\pm$ 0.72 & 776M   \\ 
\hline
UnifiedIO-XL    & 5.76 $\pm$ 0.85 & 2.9B   \\ 
\hline
Ming-Omni          & 8.88 $\pm$ 1.1  & 24B    \\ 
\hline
LlamaGen        & 7.61 $\pm$ 0.64 & 780M   \\ 
\hline
UniGen         & 7.15 $\pm$ 1.27 & 1B     \\
\hline
\end{tabular}
}
\end{table}

\begin{figure}[t]
\begin{center}
  \includegraphics[width=1\linewidth]{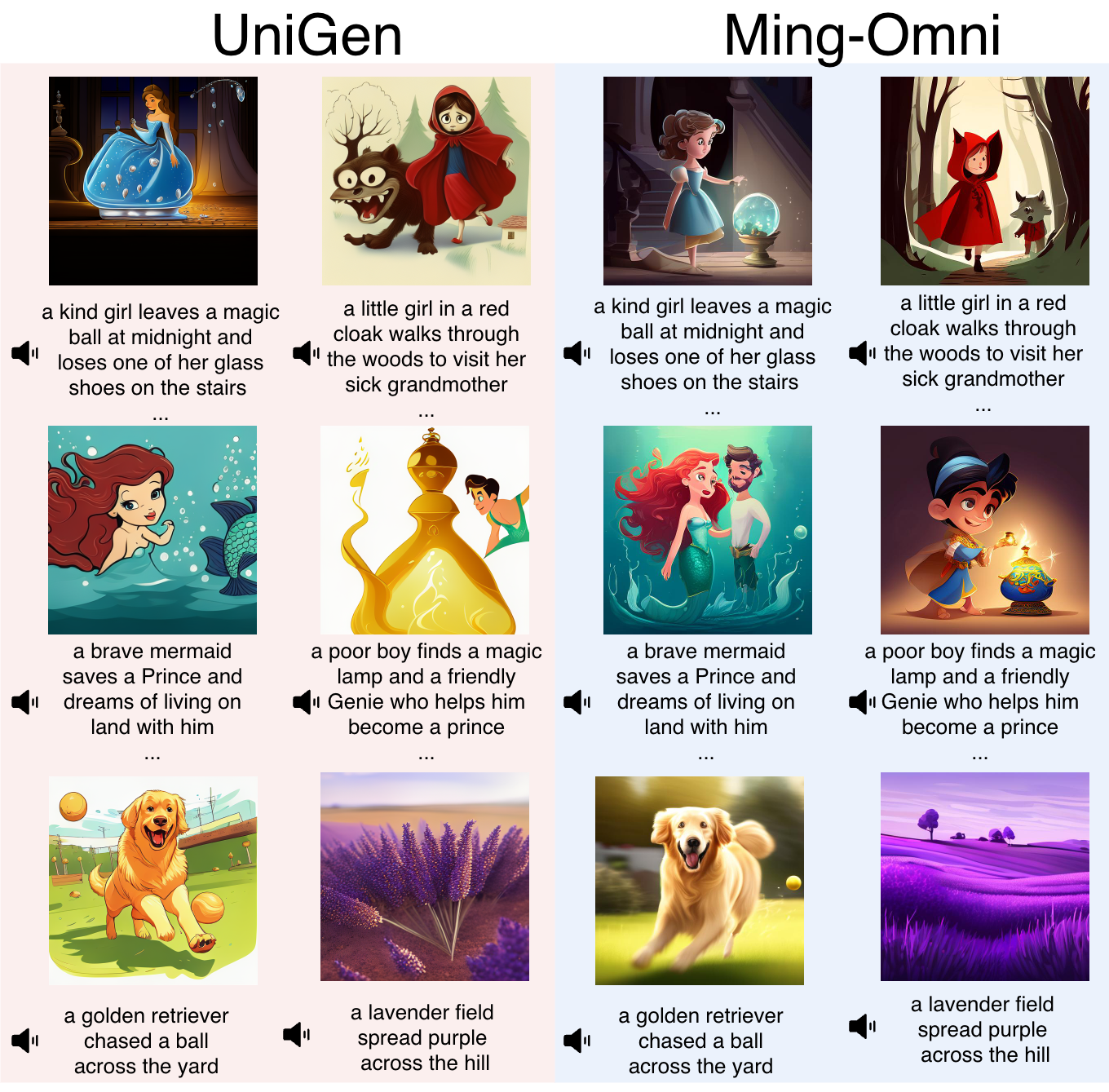}
\end{center}
\caption{Qualitative comparison of simultaneous multimodal generation between UniGen and Ming-Omni. Note that Whisper-V2 is used to transcribe speech into text.}
\label{fig:mmgen}
\end{figure}

Table \ref{table:image_quality_is} presents a comparison of the IS between UniGen and the recent multimodal-generation LLM, evaluated on 250 images generated from text prompts produced by ChatGPT \cite{openai_gpt-4_2023} on diverse topics. UniGen achieves an IS of $7.15 \pm 1.27$, maintaining competitive performance against LlamaGen ($7.61 \pm 0.64$) and Ming-Omni ($8.88 \pm 1.1$). Qualitative comparisons are illustrated in Figure \ref{fig:mmgen}. Despite having only 1B parameters, significantly smaller than Ming-Omni’s \cite{Mingomni2025} with 24B parameters, UniGen remains competitive and even surpasses UnifiedIO-XL \cite{UnifiedIO}. These results indicate that UniGen maintains high-quality image generation without relying on large-scale models, highlighting the effectiveness of its design.


\begin{table}[h]
\centering
\caption{Multimodal Ranking Scores for Knowledge Acquisition Across Modalities, Unit: \%}
\label{tab:ranking_metric}
\resizebox{\linewidth}{!}{%
\begin{tabular}{|l|c|c|c|} 
\hline
\multicolumn{4}{|c|}{Knowledge acquisition level}                                                        \\ 
\hline
\textbf{Modality}       & \textbf{Excellent} & \textbf{Acceptable} & \textbf{Less Effective}  \\ 
\hline
Text + Speech + Image   & \cellcolor{red!30}56.95   & 5.96                     & 3.97                     \\ 
\hline
Text + Image            & \cellcolor{blue!30}17.88  & 13.25                    & 0.66                     \\ 
\hline
Text + Speech           & \cellcolor{green!30}9.27  & 9.27                     & 1.32                     \\ 
\hline
Speech + Image          & 2.65                      & \cellcolor{red!30}27.81   & 0.66                     \\
\hline
Text                    & 5.96                      & \cellcolor{green!30}15.89 & \cellcolor{red!30}39.74  \\ 
\hline
Image                   & 3.97                      & \cellcolor{blue!30}17.22  & \cellcolor{green!30}25.83\\ 
\hline
Speech                  & 3.31                      & 10.60                    & \cellcolor{blue!30}27.81 \\ 
\hline
\end{tabular}
}

{\footnotesize
  \textcolor{red!30}{\rule{0.8em}{0.8em}} = 1st ranked\,
  \textcolor{blue!30}{\rule{0.8em}{0.8em}} = 2nd ranked\,
  \textcolor{green!30}{\rule{0.8em}{0.8em}} = 3rd ranked
}
\end{table}

\subsection{Multimodal Ranking}

Table~\ref{tab:ranking_metric} reports the multimodal ranking results used to assess the effectiveness of information acquisition. The combination of text input with UniGen’s output (speech and image) receives the highest proportion of Excellent ratings (56.95\%). Dual-modality configurations (Speech + Image) are primarily categorized as Acceptable (27.81\%), while single-modality options are rated as Less Effective. These results suggest that tri-modality (text + speech + image) from UniGen's output plays an important role in improving information comprehension. 

\section{Conclusion}
In this paper, we propose UniGen, a unified, parameter-efficient multimodal generative model that enables fully integrated multimodal generation within a single network. 
Built upon a shared autoregressive backbone augmented with the proposed synaptic-adaptive layers, UniGen enables high-fidelity image synthesis and natural speech generation without sacrificing its core generative modeling capacity.
Extensive experiments show that UniGen achieves performance on par with large-scale multimodal systems in both image generation and speech synthesis. 

\noindent\textbf{Acknowledgments} 
Part of this work was supported by JSPS KAKENHI Grant Numbers JP21H05054, JP23K21681, JP24K0296, and JP25H01139, as well as JST NEXUS (JPMJNX25C1).

\bibliographystyle{IEEEtran}
\bibliography{references}

\begin{thebibliography}{10}
\providecommand{\url}[1]{#1}
\csname url@samestyle\endcsname
\providecommand{\newblock}{\relax}
\providecommand{\bibinfo}[2]{#2}
\providecommand{\BIBentrySTDinterwordspacing}{\spaceskip=0pt\relax}
\providecommand{\BIBentryALTinterwordstretchfactor}{4}
\providecommand{\BIBentryALTinterwordspacing}{\spaceskip=\fontdimen2\font plus
\BIBentryALTinterwordstretchfactor\fontdimen3\font minus \fontdimen4\font\relax}
\providecommand{\BIBforeignlanguage}[2]{{%
\expandafter\ifx\csname l@#1\endcsname\relax
\typeout{** WARNING: IEEEtran.bst: No hyphenation pattern has been}%
\typeout{** loaded for the language `#1'. Using the pattern for}%
\typeout{** the default language instead.}%
\else
\language=\csname l@#1\endcsname
\fi
#2}}
\providecommand{\BIBdecl}{\relax}
\BIBdecl

\bibitem{openai_gpt-4_2023}
{OpenAI}, ``{GPT}-4 {Technical} {Report},'' \emph{CoRR}, 2023.

\bibitem{dubey_llama_2024}
A.~Dubey, A.~Jauhri, and et~al., ``The {Llama} 3 {Herd} of {Models},'' \emph{CoRR}, 2024.

\bibitem{yang_qwen25_2024}
A.~Yang, B.~Yang, B.~Zhang, B.~Hui, B.~Zheng, B.~Yu, C.~Li, D.~Liu, F.~Huang, H.~Wei, H.~Lin, J.~Yang, J.~Tu, J.~Zhang, J.~Yang, J.~Yang, J.~Zhou, J.~Lin, K.~Dang, K.~Lu, K.~Bao, K.~Yang, L.~Yu, M.~Li, M.~Xue, P.~Zhang, Q.~Zhu, R.~Men, R.~Lin, T.~Li, T.~Xia, X.~Ren, X.~Ren, Y.~Fan, Y.~Su, Y.~Zhang, Y.~Wan, Y.~Liu, Z.~Cui, Z.~Zhang, and Z.~Qiu, ``Qwen2.5 {Technical} {Report},'' \emph{CoRR}, 2024.

\bibitem{van_den_oord_neural_2017}
A.~Van Den~Oord, O.~Vinyals, and {others}, ``Neural discrete representation learning,'' \emph{Advances in neural information processing systems}, vol.~30, 2017.

\bibitem{borsos2023audiolm}
Z.~Borsos, R.~Marinier, D.~Vincent, E.~Kharitonov, O.~Pietquin, M.~Sharifi, D.~Roblek, O.~Teboul, D.~Grangier, M.~Tagliasacchi \emph{et~al.}, ``Audiolm: a language modeling approach to audio generation,'' \emph{IEEE/ACM transactions on audio, speech, and language processing}, vol.~31, pp. 2523--2533, 2023.

\bibitem{sun_autoregressive_2024}
P.~Sun, Y.~Jiang, S.~Chen, S.~Zhang, B.~Peng, P.~Luo, and Z.~Yuan, ``Autoregressive {Model} {Beats} {Diffusion}: {Llama} for {Scalable} {Image} {Generation},'' \emph{CoRR}, 2024.

\bibitem{tian_visual_2024}
K.~Tian, Y.~Jiang, Z.~Yuan, B.~Peng, and L.~Wang, ``Visual {Autoregressive} {Modeling}: {Scalable} {Image} {Generation} via {Next}-{Scale} {Prediction},'' in \emph{Advances in {Neural} {Information} {Processing} {Systems} 38: {Annual} {Conference} on {Neural} {Information} {Processing} {Systems} 2024}.

\bibitem{jing2025enhancing}
X.~Jing, K.~Zhou, A.~Triantafyllopoulos, and B.~W. Schuller, ``Enhancing emotional text-to-speech controllability with natural language guidance through contrastive learning and diffusion models,'' in \emph{ICASSP 2025-2025 IEEE International Conference on Acoustics, Speech and Signal Processing (ICASSP)}.\hskip 1em plus 0.5em minus 0.4em\relax IEEE, 2025, pp. 1--5.

\bibitem{wu2025smiip}
Z.~Wu, D.~Liu, J.~Liu, Y.~Wang, L.~Li, L.~Jin, H.~Bu, P.~Zhang, and M.~Li, ``Smiip-nv: A multi-annotation non-verbal expressive speech corpus in mandarin for llm-based speech synthesis,'' in \emph{Proceedings of the 33rd ACM International Conference on Multimedia}, 2025, pp. 12\,564--12\,570.

\bibitem{wang_neural_2023}
C.~Wang, S.~Chen, Y.~Wu, Z.~Zhang, L.~Zhou, S.~Liu, Z.~Chen, Y.~Liu, H.~Wang, J.~Li, L.~He, S.~Zhao, and F.~Wei, ``Neural {Codec} {Language} {Models} are {Zero}-{Shot} {Text} to {Speech} {Synthesizers},'' \emph{CoRR}.

\bibitem{gao2025multigen}
X.~Gao, H.~Zhang, and N.~Chen, ``Multigen: Child-friendly multilingual speech generator with llms,'' in \emph{Companion Proceedings of the 27th International Conference on Multimodal Interaction}, 2025, pp. 199--204.

\bibitem{pei2026unified}
H.~Pei, S.~Liu, Y.~Liu, J.~Yu, Y.~Qian, G.~Huang, S.~Zhao, and Y.~Lu, ``A unified neural codec language model for selective editable text to speech generation,'' \emph{arXiv preprint arXiv:2601.12480}, 2026.

\bibitem{xie2025towards}
T.~Xie, Y.~Rong, P.~Zhang, W.~Wang, and L.~Liu, ``Towards controllable speech synthesis in the era of large language models: A systematic survey,'' in \emph{Proceedings of the 2025 Conference on Empirical Methods in Natural Language Processing}, 2025, pp. 764--791.

\bibitem{du_cosyvoice_2024}
Z.~Du, Y.~Wang, Q.~Chen, X.~Shi, X.~Lv, T.~Zhao, Z.~Gao, Y.~Yang, C.~Gao, H.~Wang, and {others}, ``Cosyvoice 2: {Scalable} streaming speech synthesis with large language models,'' \emph{CoRR}, 2024.

\bibitem{gao2025prompt}
X.~Gao, H.~Zhang, and N.~F. Chen, ``Prompt-unseen-emotion: Mixed emotional speech synthesis with prompt-llm contextual knowledge,'' \emph{IEEE Signal Processing Letters}, vol.~32, pp. 4259--4263, 2025.

\bibitem{wang_spark-tts_2025}
X.~Wang, M.~Jiang, Z.~Ma, Z.~Zhang, S.~Liu, L.~Li, Z.~Liang, Q.~Zheng, R.~Wang, X.~Feng, W.~Bian, Z.~Ye, S.~Cheng, R.~Yuan, Z.~Zhao, X.~Zhu, J.~Pan, L.~Xue, P.~Zhu, Y.~Chen, Z.~Li, X.~Chen, L.~Xie, Y.~Guo, and W.~Xue, ``Spark-{TTS}: {An} {Efficient} {LLM}-{Based} {Text}-to-{Speech} {Model} with {Single}-{Stream} {Decoupled} {Speech} {Tokens},'' 2025.

\bibitem{gao2025emo}
X.~Gao, C.~Zhang, Y.~Chen, H.~Zhang, and N.~F. Chen, ``Emo-dpo: Controllable emotional speech synthesis through direct preference optimization,'' in \emph{ICASSP 2025-2025 IEEE International Conference on Acoustics, Speech and Signal Processing (ICASSP)}.\hskip 1em plus 0.5em minus 0.4em\relax IEEE, 2025, pp. 1--5.

\bibitem{luoopenomni}
R.~Luo, T.-E. Lin, H.~Zhang, Y.~Wu, X.~Liu, Y.~Li, L.~Chen, J.~Li, L.~Zhang, X.~Xia \emph{et~al.}, ``Openomni: Advancing open-source omnimodal large language models with progressive multimodal alignment and real-time emotional speech synthesis,'' in \emph{The Thirty-ninth Annual Conference on Neural Information Processing Systems}.

\bibitem{Mingomni2025}
\BIBentryALTinterwordspacing
I.~AI, ``Ming-omni: A unified multimodal model for perception and generation,'' 2025. [Online]. Available: \url{https://arxiv.org/abs/2506.09344}
\BIBentrySTDinterwordspacing

\bibitem{kim_conditional_2021}
J.~Kim, J.~Kong, and J.~Son, ``Conditional {Variational} {Autoencoder} with {Adversarial} {Learning} for {End}-to-{End} {Text}-to-{Speech},'' in \emph{Proceedings of the 38th {International} {Conference} on {Machine} {Learning}}.\hskip 1em plus 0.5em minus 0.4em\relax PMLR.

\bibitem{hu_lora_2022}
E.~J. Hu, Y.~Shen, P.~Wallis, Z.~Allen-Zhu, Y.~Li, S.~Wang, L.~Wang, and W.~Chen, ``{LoRA}: {Low}-{Rank} {Adaptation} of {Large} {Language} {Models}.'' in \emph{{ICLR}}, 2022.

\bibitem{zen_libritts_2019}
H.~Zen, V.~Dang, R.~Clark, Y.~Zhang, R.~J. Weiss, Y.~Jia, Z.~Chen, and Y.~Wu, ``Libritts: {A} corpus derived from librispeech for text-to-speech,'' 2019.

\bibitem{loshchilov_decoupled_2019}
I.~Loshchilov and F.~Hutter, ``Decoupled {Weight} {Decay} {Regularization},'' in \emph{7th {International} {Conference} on {Learning} {Representations}, {ICLR} 2019, {New} {Orleans}, {LA}, {USA}}.\hskip 1em plus 0.5em minus 0.4em\relax OpenReview.net.

\bibitem{radford_robust_2023}
A.~Radford, J.~W. Kim, T.~Xu, G.~Brockman, C.~McLeavey, and I.~Sutskever, ``Robust {Speech} {Recognition} via {Large}-{Scale} {Weak} {Supervision},'' in \emph{International {Conference} on {Machine} {Learning}, {ICML} 2023, {Honolulu}, {Hawaii}, {USA}}, ser. Proceedings of {Machine} {Learning} {Research}.\hskip 1em plus 0.5em minus 0.4em\relax PMLR.

\bibitem{InceptionScore}
\BIBentryALTinterwordspacing
T.~Salimans, I.~J. Goodfellow, W.~Zaremba, V.~Cheung, A.~Radford, and X.~Chen, ``Improved techniques for training gans,'' in \emph{Advances in Neural Information Processing Systems 29: Annual Conference on Neural Information Processing Systems 2016, December 5-10, 2016, Barcelona, Spain}, D.~D. Lee, M.~Sugiyama, U.~von Luxburg, I.~Guyon, and R.~Garnett, Eds., 2016, pp. 2226--2234. [Online]. Available: \url{https://proceedings.neurips.cc/paper/2016/hash/8a3363abe792db2d8761d6403605aeb7-Abstract.html}
\BIBentrySTDinterwordspacing

\bibitem{UnifiedIO}
\BIBentryALTinterwordspacing
J.~Lu, C.~Clark, R.~Zellers, R.~Mottaghi, and A.~Kembhavi, ``{UNIFIED-IO:} {A} unified model for vision, language, and multi-modal tasks,'' in \emph{The Eleventh International Conference on Learning Representations, {ICLR} 2023, Kigali, Rwanda, May 1-5, 2023}.\hskip 1em plus 0.5em minus 0.4em\relax OpenReview.net, 2023. [Online]. Available: \url{https://openreview.net/forum?id=E01k9048soZ}
\BIBentrySTDinterwordspacing

\end{thebibliography}

\end{document}